\documentclass[11pt]{article}
\usepackage[margin=1in]{geometry}
\usepackage{amsmath,amssymb,amsthm,mathtools,bm}
\usepackage[colorlinks=true,linkcolor=blue,urlcolor=blue]{hyperref}
\usepackage{microtype}
\newtheorem{theorem}{Theorem}[section]
\newtheorem{lemma}[theorem]{Lemma}
\newtheorem{proposition}[theorem]{Proposition}
\newtheorem{corollary}[theorem]{Corollary}
\theoremstyle{plain}\newtheorem{definition}[theorem]{Definition}
\theoremstyle{remark}\newtheorem{remark}[theorem]{Remark}
\newcommand{\E}{\mathbb E}
\newcommand{\EZ}{\mathbb E_{Z\sim\Normal(0,1)}}
\newcommand{\Ezero}{\mathbb E_{(S,Z)\sim P_0}}
\newcommand{\Prob}{\mathbb P}
\newcommand{\Var}{\operatorname{Var}}

\newcommand{\KL}{D_{\mathrm{KL}}}
\newcommand{\Normal}{\mathcal N}
\newcommand{\R}{\mathbb R}
\title{An Information Bound for Balanced Splitting of a Gaussian Mixture}
\author{Alireza Bahraini\thanks{Email: \href{mailto:bahraini@sharif.edu}{bahraini@sharif.edu}.}\\
\small Department of Mathematical Sciences, Sharif University of Technology\\
\small P.O. Box 11155-9415, Tehran, Iran}
\date{Research manuscript}
\begin{document}
\maketitle
\begin{abstract}
We study randomized assignments to two output groups in an equally weighted mixture of two univariate Gaussian distributions with a common variance. The assignment may depend on both the observation and its source label, but each output group must have probability one half conditional on either source. We prove that the gain in expected Gaussian log score from fitting one Gaussian to each assigned group, rather than one Gaussian to the entire population, is at most the conditional mutual information between the observation and the output label given the source label. Equality holds if and only if the output label is assigned by a fair coin independent of both the observation and its source. The proof combines the Gaussian maximum-entropy property with a two-dimensional covariance determinant inequality and imposes no symmetry, monotonicity, or parametric restriction on the assignment rule. We also give an exact information decomposition and show that minimizing the information cost at prescribed output moments is a convex problem indexed by two aggregate moments. A separate finite-bin counting argument interprets the information cost as a deficit in the log number of assignments per observation.
\end{abstract}

\section*{Introduction}
Let $x$ denote the observed data, $Z$ a discrete latent variable, and $p_\theta(x,z)$ their joint model. Here $x$ may represent the entire dataset and $z$ the corresponding vector of latent labels. The observed-data log-likelihood is
\[
\ell_{\mathrm{obs}}(\theta;x)=\log p_\theta(x)=\log\sum_z p_\theta(x,z).
\]
This is a function of $\theta$ for fixed data $x$: the sum accounts for all possible latent labels without selecting any one of them. For fixed $x$ and $\theta$, Bayes' rule gives a different object, the posterior distribution over latent labels, $p_\theta(z\mid x)=p_\theta(x,z)/p_\theta(x)$.

To describe EM~\cite{dempster-laird-rubin} and Classification EM (CEM)~\cite{celeux-govaert} in a common framework, we use the variational formulation of EM~\cite{neal-hinton}. Introduce a distribution $q(\cdot\mid x)$ over the possible values of $Z$ and define
\[
\mathcal F(\theta,q;x)=\sum_z q(z\mid x)\log p_\theta(x,z)+H(q(\cdot\mid x)),
\qquad H(q(\cdot\mid x))=-\sum_z q(z\mid x)\log q(z\mid x).
\]
The first term averages the joint log-likelihood over possible latent values. By Bayes' rule,
\[
\mathcal F(\theta,q;x)=\ell_{\mathrm{obs}}(\theta;x)-D_{\mathrm{KL}}\!\left(q(\cdot\mid x)\,\Vert\,p_\theta(\cdot\mid x)\right).
\]
The distribution $q(\cdot\mid x)$ is not assumed to be the posterior; it is chosen subject to the restrictions of the algorithm.

Both algorithms alternate between choosing $q$ under the current model and fitting the model using that choice. At iteration $t$, we hold $\theta=\theta^{(t)}$ fixed and choose $q^{(t)}(\cdot\mid x)$ to maximize $\mathcal F$ over the allowed distributions. We then hold $q^{(t)}(\cdot\mid x)$ fixed and maximize over $\theta$. Since the entropy term does not change in this second step, the update is
\[
\theta^{(t+1)}\in\operatorname*{arg\,max}_{\theta}\sum_z q^{(t)}(z\mid x)\log p_\theta(x,z).
\]
Holding $q^{(t)}(\cdot\mid x)$ fixed does not mean using the same weights for every observation. It means that the weights computed from the data under $\theta^{(t)}$ are not recomputed for each candidate $\theta$ during the fitting step. They are recomputed at the next iteration.

In ordinary EM, $q(\cdot\mid x)$ can be any distribution over the latent values. The E-step chooses $q^{(t)}(\cdot\mid x)=p_{\theta^{(t)}}(\cdot\mid x)$, making the KL divergence zero. The M-step uses this posterior as fixed weights in the parameter update. In a mixture of independent observations, each observation contributes to the fit of each component according to its own posterior probabilities. Maximizing $\mathcal F$ over unrestricted $q$ recovers the observed-data log-likelihood, the criterion ordinary EM is designed to increase.

Classification EM restricts $q(\cdot\mid x)$ to point masses. Choosing $q=\delta_y$ means selecting a single latent configuration $y$; in a mixture, $y=(y_1,\ldots,y_n)$ assigns each observation to one component. A point mass has zero entropy, so
\[
\mathcal F(\theta,\delta_y;x)=\log p_\theta(x,y)=\ell_{\mathrm{obs}}(\theta;x)+\log p_\theta(y\mid x).
\]
This joint log-likelihood of the data and the selected labels is the classification log-likelihood. With $\theta$ fixed, maximizing it over $y$ amounts to selecting the most probable latent configuration under the posterior. For independent observations in a mixture, this amounts to choosing the most probable component separately for each observation. The fitting step then holds the labels fixed and updates $\theta$, so each observation contributes only to its assigned component.

The weights thus depend on the data in both methods. Ordinary EM retains the posterior probabilities as weights; Classification EM replaces them with a definite assignment. Different restrictions on $q$ give rise to different criteria: the observed-data log-likelihood and the classification log-likelihood, respectively.

For a Gaussian mixture, the distinction between the two criteria is particularly clear after the fitting step of Classification EM. Let $y_i$ be the current label of observation $x_i$. Holding these labels fixed, we fit each Gaussian using only the observations assigned to its group. Let $\widehat\phi_k$ denote the resulting Gaussian density for group $k$. If the mixture weights are estimated rather than fixed, the fitted weight $\widehat\pi_k$ is the proportion of observations assigned to group $k$. The fitted mixture density is then
\[
 \widehat q(x)=\sum_k \widehat\pi_k\widehat\phi_k(x).
\]
For a given assignment $y=(y_1,\ldots,y_n)$, the fitted Gaussian densities can be evaluated in two ways. The observed-data log-likelihood evaluates the fitted mixture without using the assigned labels:
\[
\ell_{\mathrm{mix}}=\sum_{i=1}^n\log\!\left(\sum_k\widehat\pi_k\widehat\phi_k(x_i)\right).
\]
The average within-group Gaussian log score, by contrast, evaluates each observation only under the Gaussian fitted to its assigned group:
\[
\frac1n\sum_{i=1}^n\log\widehat\phi_{y_i}(x_i).
\]
When the mixture weights are fixed and equal, this second score is the classification log-likelihood per observation up to an additive constant. It is the score we use below to measure the gain from fitting separate Gaussians to the output groups. We do not use the observed-data log-likelihood to rank the resulting fits. For a related use of within-group criteria in clustering, see Banerjee et al.~\cite{banerjee-et-al}.

\paragraph{Population model and admissible assignments.} Let $S\in\{-1,+1\}$ be the source label, with $\mathbb P(S=s)=1/2$. After centering and scaling, write the population model as
\[
X=aS+Z,\qquad a\ge 0,\qquad Z\sim\mathcal N(0,1),\qquad Z\perp S.
\]
The population law of $(S,X)$ is fixed. The variable we choose is a rule for generating an output label $Y\in\{-1,+1\}$. Such a rule is specified by measurable functions $\rho_s:\mathbb R\to[0,1]$ through
\[
\mathbb P(Y=+1\mid S=s,X=x)=\rho_s(x).
\]
We call a rule admissible if it is balanced within each source:
\[
\mathbb E[\rho_s(X)\mid S=s]=\frac12,\qquad s\in\{-1,+1\}.
\]
Consequently, $\mathbb P(Y=y)=1/2$ and $\mathbb P(S=s\mid Y=y)=1/2$ for all $s,y$. This constraint fixes the source proportions in each output group, but it does not fix the law of $X$ within either group. The output label $Y$ is an assignment, not an estimate of $S$.

\paragraph{Fitting gain and information cost.} Fix an admissible assignment rule $\rho=(\rho_{-1},\rho_{+1})$, and let $Y$ be the output label it assigns to $X$. For each output group $y\in\{-1,+1\}$, we consider Gaussian densities $g_{\mu_y,v_y}$, where $\mu_y$ is the mean and $v_y>0$ is the variance. For a fixed choice of these parameters, an observation $X$ assigned to group $Y$ receives the log score $\log g_{\mu_Y,v_Y}(X)$.

We average this score over the joint distribution of $(X,Y)$ induced by $\rho$, and write $\mathbb E_\rho$ for expectation under this distribution. Thus, within each group $y$, the score is averaged over the actual conditional distribution of $X$ given $Y=y$, not over the candidate Gaussian. The optimized within-group log score is
\[
L(\rho)=\sup_{\substack{\mu_{-1},\mu_{+1}\in\mathbb R\\v_{-1},v_{+1}>0}}\mathbb E_\rho\!\left[\log g_{\mu_Y,v_Y}(X)\right].
\]
The mean and variance are optimized separately in each group. The maximizing Gaussian for group $y$ has mean $\mathbb E_\rho[X\mid Y=y]$ and variance $V_y=\operatorname{Var}_\rho(X\mid Y=y)$.

Our reference rule is $\rho_{0,s}(x)=1/2$ for both sources: an independent fair coin chooses the output label. Under this rule, both output groups have the original law of $X$, whose variance is $1+a^2$. The fitting gain is therefore
\[
G(\rho)=L(\rho)-L(\rho_0)=\frac14\log\frac{(1+a^2)^2}{V_{-1}V_{+1}}.
\]
We compare this gain with the information cost
\[
C(\rho)=I(X;Y\mid S)=H(Y\mid S)-H(Y\mid X,S)=\log 2-\mathbb E\!\left[h\!\left(\rho_S(X)\right)\right],
\]
where $h(u)=-u\log u-(1-u)\log(1-u)$ is the binary entropy. Under sourcewise balance, $H(Y\mid S)=\log 2$; thus $C(q)$ measures the reduction in assignment entropy, relative to the fair coin, when $X$ is known in addition to $S$.

\paragraph{Main result.} Can separate Gaussian fits improve the within-group log score by more than the assignment costs in information? We prove that every admissible rule satisfies
\[
G(\rho)\le C(\rho),
\]
with equality if and only if $\rho_S(X)=1/2$ almost surely. Equivalently, the independent fair coin uniquely maximizes the net gain $G-C$, up to null sets.

The Gaussian fitting gain $G$ depends on the variances $\operatorname{Var}(X\mid Y=y)$, whereas the Gaussian maximum-entropy bound gives a lower bound on $C$ in terms of the variances $\operatorname{Var}(X\mid S=s,Y=y)$. The key step is to show, using a two-dimensional covariance determinant argument, that this lower bound is at least $G$ for every admissible rule. We also give an exact information decomposition of $G-C$ and formulate the minimum information cost at prescribed output moments as a convex optimization problem.

\paragraph{Related work.} Consider a two-component mixture with density $f=p f_1+(1-p)f_2$. Let $J$ be the component label, chosen with probabilities $p$ and $1-p$, and let $U$ be the observation drawn from the chosen component. The information that $U$ provides about $J$ is
\[
 I(J;U)=H(J)-H(J\mid U),
\]
where $H(J)$ is the uncertainty about the label before observing $U$, and $H(J\mid U)$ is the average uncertainty remaining after observing it. Since $J$ is discrete, $H(J\mid U)\geq 0$, so $I(J;U)\leq H(J)$.

This elementary bound depends only on the mixture weights. It is the same whether $f_1$ and $f_2$ are identical or have disjoint supports, although $U$ tells us nothing about $J$ in the first case and determines $J$ in the second. Melbourne et al.~\cite{melbourne-et-al} refine the bound by taking the overlap of the component densities into account. In the two-component case, their bound reads
\[
 I(J;U)\leq H(J)\,\operatorname{TV}(f_1,f_2),
 \qquad \operatorname{TV}(f_1,f_2)=\frac12\int |f_1(u)-f_2(u)|\,du.
\]
The bound is exact in both cases just described and is smaller than $H(J)$ whenever the densities overlap and $H(J)>0$. When the differential entropies are finite, the same information quantity can be written as
\[
 I(J;U)=h(f)-p\,h(f_1)-(1-p)\,h(f_2).
\]
Thus the bound also controls the increase in differential entropy due to mixing, relative to the weighted average of the component entropies. Here $J$ is the label of the component that generated the observation, not an output label assigned by a rule as in our setting.

Fix a feasible set of means and variances for the two output groups. Different admissible assignment rules can produce the same means and variances. These rules all give the same Gaussian fitting gain $G$, but they need not have the same information cost $C$. The auxiliary problem in Section~\ref{sec:convex} asks for the smallest $C$ among the rules that produce those prescribed means and variances.

This is an instance of Csisz\'ar's information-projection problem~\cite{csiszar}. Each assignment rule induces a joint law $P$ of $(S,X,Y)$. The reference law $Q$ has the same marginal law of $(S,X)$, but assigns $Y$ by an independent fair coin. Under sourcewise balance,
\[
D_{\mathrm{KL}}(P\|Q)=\log 2-H_P(Y\mid S,X)=I_P(X;Y\mid S)=C.
\]
Thus minimizing $C$ amounts to finding the joint law closest to $Q$ in KL divergence, subject to the prescribed group means and variances, sourcewise balance, and the fixed population law of $(S,X)$. These constraints are affine in $P$: the group probabilities are fixed, and once the group means are prescribed, fixing the variances is equivalent to fixing the second moments.

Let $P^\star$ be the information projection of $Q$ onto the family of joint laws with the prescribed group means and variances. Csisz\'ar's Pythagorean inequality (Theorem~2.2 in \cite{csiszar}) states that every feasible law $P$ satisfies
\[
D_{\mathrm{KL}}(P\|Q)-D_{\mathrm{KL}}(P^\star\|Q)
\ge D_{\mathrm{KL}}(P\|P^\star).
\]
This inequality bounds the \emph{excess cost} of using $P$ rather than $P^\star$. Our main theorem instead bounds the \emph{minimum cost itself}: for every feasible choice of group means and variances, $D_{\mathrm{KL}}(P^\star\|Q)$ is at least as large as the corresponding Gaussian fitting gain $G$.

These works clarify two distinct aspects of the present problem. The entropy bounds of Melbourne et al. concern the entropy of a mixture with specified components; here the conditional component laws are induced by the selection rule, and each output's optimized Gaussian score depends on its moments rather than its differential entropy. The information-projection formulation explains the convex minimization at fixed moments, but does not compare its value with the Gaussian fitting gain as the moments vary. To prove $G\leq C$ for every admissible rule, we use Gaussian maximum entropy~\cite{cover-thomas} and a covariance argument that connects variances conditional on both source and output to the variances conditional only on output.

\paragraph{Organization.} Section~\ref{sec:model} introduces a single benchmark for both parts of the comparison. An independent fair coin leaves the population law unchanged in each output group and maximizes assignment entropy under sourcewise balance. Relative to this benchmark, $G$ is the increase in optimized log score obtained by fitting the output groups separately, and $C$ is the entropy lost when the assignment is allowed to depend on the data and the source. Section~\ref{sec:main} states the result: no admissible assignment has $G>C$, and equality is possible only for the independent fair coin.

The main difficulty is that these quantities involve different conditional laws. The Gaussian score uses variances of the observation conditional on the output label, whereas Gaussian maximum entropy bounds the information cost using variances conditional on both the source and output labels. Section~\ref{sec:moments} derives both sets of variances and verifies their positivity. In Section~\ref{sec:proof}, the maximum-entropy bound gives a lower bound on $C$ in terms of the product of the four source-and-output conditional variances. To compare this bound with $G$, we examine the joint covariance of the source indicator and the standardized within-source noise in each output group. Its determinant is the average of the two within-source variances in that group, and its quadratic form in the direction corresponding to the observation gives the output-group variance. Comparing the products of these determinants and variances supplies the step connecting the entropy bound to the fitting score.

Section~\ref{sec:equality} explains why the bound is strict for every nontrivial rule. When the source means are distinct, equality in the matrix inequalities forces the two fitted variances to equal the population variance. The gain is then zero, and equality requires zero information cost. When the means coincide, the marginal population is Gaussian; the proof instead uses the fact that a Gaussian cannot be expressed as an equal mixture of two different Gaussian laws.

Sections~\ref{sec:decomposition} and~\ref{sec:convex} address different aspects of the objective. The first expresses $G-C$ as the decrease in divergence to moment-matching Gaussians, minus $I(S;Y\mid X)$, the additional dependence between source and output after observing the data. The second asks how little information a rule can use while achieving a prescribed pair of output moments. Those moments determine the fitting gain, so the remaining optimization is convex in the rule; a logistic--quadratic rule provides an optimality certificate when it satisfies the prescribed constraints.

Section~\ref{sec:counting} gives a finite-bin interpretation: comparing assignment counts at fixed bin sizes with those of the balanced reference yields the entropy deficit per observation. This counts class members, not their weighted contribution to a finite-sample objective. Section~\ref{sec:scope} records the consequences for larger information penalties, common odd centered rules, and common variances other than one. Section~\ref{sec:conclusion} closes by distinguishing the population result from any claim about finite-sample partition weights.

\section{Model, admissible selections, and objectives}\label{sec:model}
\subsection{Probability model}

The model has two distinct kinds of labels. The source label $S$ says which Gaussian component generated an observation. Later, the output label $Y$ will say to which of two new groups we assign that observation. These labels must not be confused: the purpose of selection is to regroup observations, not necessarily to recover their source labels.

The parameter $a$ is half the distance between the two source means. The noise variable $Z$ measures displacement from the mean of the source that generated the observation. Both source components have noise variance one.
Fix a separation parameter $a\geq0$. Let $S$ and $Z$ be independent random variables such that
\[
\Prob(S=+1)=\Prob(S=-1)=\frac12,
\qquad Z\sim\Normal(0,1).
\]
Define the observation
\begin{equation}\label{eq:model}
X=aS+Z,\qquad v=1+a^2.
\end{equation}
Thus the original observation has mean zero and variance $v$, and $X\mid S=s\sim\Normal(sa,1)$. We distinguish the source law from the selected conditional laws. Write
\[
\phi(z)=\frac{e^{-z^2/2}}{\sqrt{2\pi}},\qquad
P_0(\{s\}\times dz)=\frac12\phi(z)\,dz.
\]
For a function of the source and noise, our notation is
\[
\Ezero F(S,Z)=\frac12\sum_{s=\pm1}\int_{\R}F(s,z)\phi(z)\,dz,
\qquad
\EZ g(Z)=\int_{\R}g(z)\phi(z)\,dz.
\]
In particular, $\Ezero X=0$ and $\Var_{P_0}(X)=v$. Neither of these expectations is taken under a selected output group. Conditional expectations below always display the conditioning event; the corresponding conditional densities are specified explicitly. All logarithms are natural.

\begin{definition}[Admissible selection]
For each source $s\in\{-1,+1\}$, let $r_s:\R\to[0,1]$ be measurable. Its value $r_s(z)$ is the probability of sending an observation to output group $+1$, given that its source is $s$ and its displacement from that source mean is $z$. In symbols,
\[
r_s(z)=\Prob(Y=+1\mid S=s,Z=z).
\]
For example, $r_s(z)=1$ sends this observation to group $+1$ with certainty, $r_s(z)=0$ sends it to group $-1$ with certainty, and $r_s(z)=0.7$ sends it to group $+1$ with probability $0.7$. Thus we allow both deterministic and randomized assignments. The observation itself is $x=sa+z$, not $z$.

We call the pair of functions an admissible selection when it satisfies
\begin{equation}\label{eq:balance}
\EZ[r_s(Z)]=\int_{\R}r_s(z)\phi(z)\,dz=\frac12\qquad(s=-1,+1).
\end{equation}
Equivalently, a rule expressed in observation coordinates is $\rho_s(x)=r_s(x-sa)$.
\end{definition}

In words, balance requires half of the probability mass of each source to be sent to each output group. It is an average restriction over the original Gaussian noise distribution, not the pointwise requirement $r_s(z)=1/2$. Nor does this population restriction alone impose exact equality of group counts in a finite random sample. The assignment rule takes both the observed value $x$ and the source label $s$ as inputs. For the same value of $x$, the two sources can have different probabilities of assignment to group $+1$.

\begin{lemma}[Sourcewise balance implies independence]
\label{lem:sourcewise-balance-independence}
Under the sourcewise balance condition \eqref{eq:balance}, $Y$ is uniform
on $\{-1,+1\}$ and is independent of $S$.
\end{lemma}
\begin{proof}
For each source $s$, condition \eqref{eq:balance} gives
\[
\Prob(Y=+1\mid S=s)=\EZ[r_s(Z)]=\tfrac12.
\]
By complementation, $\Prob(Y=-1\mid S=s)=\tfrac12$ as well.
Averaging over $S$ gives $\Prob(Y=y)=\tfrac12$ for both labels $y$.
Thus $\Prob(Y=y\mid S=s)=\Prob(Y=y)$ for every $s,y$, so $S$ and $Y$
are independent.
\end{proof}

Sourcewise balance does not imply that $Y$ is independent of $Z$ or $X$.

For later use, put $q_{s,+}(z)=r_s(z)$ and $q_{s,-}(z)=1-r_s(z)$. The full joint law is
\begin{equation}\label{eq:selection-joint-law}
P(S=s,Z\in dz,Y=y)=\frac12\phi(z)q_{s,y}(z)\,dz.
\end{equation}
Consequently the selected conditional laws are
\begin{align}
P(Z\in dz\mid S=s,Y=y)&=2q_{s,y}(z)\phi(z)\,dz,\label{eq:selected-source-law}\\
P(S=s,Z\in dz\mid Y=y)&=q_{s,y}(z)\phi(z)\,dz.\label{eq:selected-group-law}
\end{align}
Thus, for every integrable function $F$,
\begin{equation}\label{eq:selected-group-expectation}
\E[F(S,Z)\mid Y=y]
=\sum_{s=\pm1}\int_{\R}F(s,z)q_{s,y}(z)\phi(z)\,dz.
\end{equation}
These selected laws are generally not Gaussian.

The factor $2$ in \eqref{eq:selected-source-law} comes from conditioning on an event of probability $1/2$ within source $s$. In \eqref{eq:selected-group-law}, the original source weight $1/2$ cancels that factor.

\subsection{Information cost}
For probability measures $P$ and $Q$ on the same measurable space, the
\textbf{Kullback--Leibler divergence} of $P$ relative to $Q$ is defined by
\[
\KL(P\|Q)=
\begin{cases}
\displaystyle \int \log\!\left(\frac{dP}{dQ}\right)\,dP,
   & \text{if } P\ll Q,\\[6pt]
+\infty, & \text{otherwise}.
\end{cases}
\]

For $p\in[0,1]$, define the binary entropy
\begin{equation}\label{eq:binary-entropy}
H_b(p)=-p\log p-(1-p)\log(1-p),\qquad 0\log0=0.
\end{equation}
It measures the uncertainty of a binary choice with probabilities $p$ and $1-p$. It is zero for a certain choice and equals $\log2$ for a fair coin. For a finite-valued random variable $A$, write $H(A)=-\sum_u\Prob(A=u)\log\Prob(A=u)$.

For a finite-valued random variable $A$, the \textbf{conditional entropy}
of $A$ given $B$ is defined by
\[
H(A\mid B)
=-\int \sum_u
\Prob(A=u\mid B=b)\,\log\Prob(A=u\mid B=b)\,P_B(db),
\]
where the sum runs over the possible values of $A$, $P_B$ is the law of $B$,
and $0\log 0=0$.

For each fixed $s,z$, the quantity
\[
r_s(z)\log(2r_s(z))+(1-r_s(z))\log(2(1-r_s(z)))
=\log2-H_b(r_s(z))
\]
measures how far the local choice departs from a fair coin. Its average under the original source and noise law will be denoted by $C$.

\paragraph{Mutual information and conditional mutual information.}
For random variables $U$ and $V$, let $P_{U,V}$ denote their
joint probability law, and let $P_U$ and $P_V$ denote their
marginal laws. Their mutual information is defined by
\[
I(U;V)
=
\KL\!\left(P_{U,V}\,\middle\|\,P_U\otimes P_V\right),
\]
where $P_U\otimes P_V$ is the joint law obtained by making
the variables independent while preserving their marginal
distributions. Thus $I(U;V)$ measures their dependence:
it is nonnegative and equals zero exactly when $U$ and $V$
are independent. Given a third random variable $W$, define
\[
I(U;V\mid W)
=
\int
\KL\!\left(
P_{U,V\mid W=w}
\,\middle\|\,
P_{U\mid W=w}\otimes P_{V\mid W=w}
\right)P_W(dw).
\]
In words, we first measure dependence within the conditional
law corresponding to a fixed value $W=w$, and then average
over $w$ under the marginal law $P_W$. Conditional laws are
understood for $P_W$-almost every $w$. If $W$ is discrete,
this average is a sum weighted by $\Pr(W=w)$.
In particular, $I(U;V\mid W=w)$ denotes the divergence
for one fixed conditional law, whereas $I(U;V\mid W)$
denotes its average over $W$.

In our model, $I(Z;Y\mid S)$ measures dependence between
the noise and the output label within each source,
averaged over the two sources with weights $1/2$:
\[
I(Z;Y\mid S)
=
\frac12\sum_{s=\pm1}I(Z;Y\mid S=s).
\]
It equals $I(X;Y\mid S)$ because, for fixed $S=s$,
the relation $X=as+Z$ is an invertible translation.
By contrast, $I(X;Y)$ measures dependence without
conditioning on the source, and $I(S;Y\mid X)$ measures
the remaining dependence between source and output
after the observation is known, averaged under the
original mixture law of $X$.
Finally, $I(S,X;Y)$ means $I((S,X);Y)$, with $(S,X)$
treated as a single random variable.
The chain rule gives
\[
I((S,X);Y)
=
I(S;Y)+I(X;Y\mid S)
=
I(X;Y)+I(S;Y\mid X).
\]
By Lemma~\ref{lem:sourcewise-balance-independence}, $S$ and $Y$ are
independent, so $I(S;Y)=0$. This and the chain rule give the information
identities used below.

The information cost of a selection is
\begin{equation}\label{eq:C}
\begin{split}
C&=I(Z;Y\mid S)=I(X;Y\mid S)\\
&=\frac12\sum_{s\in\{-1,+1\}}\int_{\R}\phi(z)\left[
 r_s(z)\log(2r_s(z))+(1-r_s(z))\log(2(1-r_s(z)))\right]dz.
\end{split}
\end{equation}
The integral here is under the original noise law $\phi(z)\,dz$, not a selected law. The outer weights $1/2$ average over the original source label $S$. The two terms inside the brackets already average over the conditional Bernoulli choice of $Y$. We use $0\log0=0$. Consequently $0\leq C\leq\log2$. Since $I(S;Y)=0$, the chain rule also gives
\begin{equation}\label{eq:Cchain}
C=I(S,X;Y)=I(X;Y)+I(S;Y\mid X).
\end{equation}

The two terms on the right describe the reduction in uncertainty
about $Y$ in two steps: first upon observing $X$, and then upon
learning $S$ once $X$ is known. By \eqref{eq:C} and the conditional
entropy identity, $C=H(Y\mid S)-H(Y\mid S,X)$. Sourcewise balance
makes $Y$ uniform both within each source and marginally, so
$H(Y\mid S)=H(Y)=\log 2$. Hence
\begin{equation}\label{eq:C-entropy}
C=H(Y)-H(Y\mid S,X)=\log 2-H(Y\mid S,X).
\end{equation}

\paragraph{Population assignment entropy.}
For a fixed source $s$ and noise value $z$, the quantity
$H_b(r_s(z))$, with $H_b$ defined in \eqref{eq:binary-entropy},
is the entropy of the randomized assignment
to the two output groups. Its average under the original
source and noise law is
\[
h(r)
:=
\frac12\sum_{s=\pm1}
\int_{\mathbb R}
H_b(r_s(z))\phi(z)\,dz.
\]
Here $\phi$ is the standard Gaussian density, and the
weights $1/2$ are the probabilities of the two sources.
Thus $h(r)=H(Y\mid S,Z)$ is the average uncertainty
remaining in the assignment when both source and noise
are known. Since $Z=X-aS$, conditioning on $(S,Z)$ is equivalent to
conditioning on $(S,X)$. Thus $h(r)=H(Y\mid S,X)$, and
\eqref{eq:C-entropy} gives
\[
C(r)=\log 2-h(r).
\]
This is an exact population identity. The finite-bin counting
interpretation is developed in Section~\ref{sec:counting}; see
\eqref{eq:counting-loss} for the logarithmic counting loss
relative to the balanced reference.

\subsection{Gaussian fitting gain}

In this subsection, we compare the Gaussian log scores of a
sourcewise balanced assignment rule $r$ and the fair-coin
reference rule $r^0$. The reference rule is defined by
$r_s^0(z)=\tfrac12$ for every source $s$ and noise value $z$:
it assigns either output label with equal probability,
regardless of the source or the observed value. Under either
rule, each observation is scored using the Gaussian fitted to
its assigned output group. The aim is to compare assignment
rules, not to estimate a Gaussian mixture.

We first define the maximized population Gaussian log-likelihood
for a given distribution. Under $r^0$, both output groups have
the full-population distribution, so they share a common
reference score. Under $r$, we compute a score for each of the
two output-group distributions. The average of these two scores
minus the reference score defines the fitting gain $G(r)$.
We then express this gain in terms of the population variance
and the two output-group variances.

\paragraph{Maximized population Gaussian log-likelihood.}
Let $W$ be a real-valued random variable with law $P_W$ and
finite, positive variance, and let $\phi_{\mu,t}$ denote the
Gaussian density with mean $\mu$ and variance $t>0$.
For a fixed pair $(\mu,t)$, the expected log-likelihood per
observation is
\[
\ell_W(\mu,t)=\mathbb E[\log\phi_{\mu,t}(W)].
\]
The expectation is taken under the actual distribution of $W$,
which need not be Gaussian. We define the maximized population
Gaussian log-likelihood by
\[
\mathcal L(W)=\sup_{\mu\in\mathbb R,\;t>0}\ell_W(\mu,t).
\]

This is the population counterpart of the maximized sample
log-likelihood per observation. For independent observations
$W_1,\ldots,W_n$ with the same law as $W$,
\[
\sup_{\mu\in\mathbb R,\;t>0}
\frac1n\sum_{i=1}^n\log\phi_{\mu,t}(W_i)
\;\xrightarrow{\mathrm{a.s.}}\;
\mathcal L(W).
\]
In the Gaussian model, this convergence follows from the
convergence of the sample mean and variance to their population
counterparts.

To calculate it, observe that
\[
\int_{\mathbb R}\log\phi_{\mu,t}(w)\,P_W(dw)
=
-\frac12\log(2\pi t)
-\frac{1}{2t}
\int_{\mathbb R}(w-\mu)^2\,P_W(dw).
\]
Writing
\[
\mu_W=\int_{\mathbb R}w\,P_W(dw),
\qquad
\sigma_W^2
=\int_{\mathbb R}(w-\mu_W)^2\,P_W(dw),
\]
the squared-error term is
\[
\int_{\mathbb R}(w-\mu)^2\,P_W(dw)
=
\sigma_W^2+(\mu_W-\mu)^2.
\]
Substituting this identity into the expected log-density gives
\[
\E[\log\phi_{\mu,t}(W)]
=-\frac12\log(2\pi t)
-\frac{\sigma_W^2+(\mu_W-\mu)^2}{2t}.
\]
Consequently, the optimal Gaussian has
$\mu=\mu_W$ and $t=\sigma_W^2$, and
\[
\mathcal L(W)
=
-\frac12\log(2\pi e\,\sigma_W^2).
\]
In words, the best-fitting Gaussian matches the mean
and variance of the true distribution. This statement
does not require that the true distribution be Gaussian.

\paragraph{Reference score.}
For $a\ne 0$, the marginal law of $X$ is an equally weighted
mixture of two distinct Gaussian distributions and is not itself
Gaussian. The Gaussian density used below defines a scoring
criterion; it is not assumed to be the true density of $X$.

Under the fair-coin rule $r^0$, the conditional law of $X$ in
either output group is the marginal law of $X$. Both groups
therefore have the same maximized population Gaussian log-likelihood.
Since $\operatorname{Var}(X)=v=1+a^2$, this common reference score is
\begin{equation}\label{eq:score-population}
\mathcal L(X)=-\frac12\log(2\pi e\,v).
\end{equation}

\paragraph{A separate Gaussian for each output group.}
After applying the selection rule, let $P_y$ denote the
conditional law of $X$ given $Y=y$, for $y\in\{-1,+1\}$.
Writing $p_y$ for the density of $P_y$, we have
\[
\begin{aligned}
p_{+1}(x)&=\sum_{s=\pm1}r_s(x-as)\,\phi(x-as),\\
p_{-1}(x)&=\sum_{s=\pm1}\bigl[1-r_s(x-as)\bigr]\,\phi(x-as).
\end{aligned}
\]
For each source $s$, the argument $x-as$ is the noise value corresponding to $X=x$. In passing from the joint density of $X$ and $Y=y$ to $p_y$, the source weight $1/2$ cancels with $\Prob(Y=y)=1/2$, which follows from \eqref{eq:balance}.
Define its mean and variance by
\[
\mu_y=\int_{\mathbb R}x\,P_y(dx),
\qquad
V_y=\int_{\mathbb R}(x-\mu_y)^2\,P_y(dx).
\]
These are moments within output group $y$, not within
source component $y$. The output groups generally
contain observations from both source components.

The notation $\mathcal L(X\mid Y=y)$ means that the same
Gaussian fitting procedure is applied to the conditional
law $P_y$:
\begin{equation}\label{eq:score-group}
\mathcal L(X\mid Y=y)
:=
\sup_{\mu\in\mathbb R,\ t>0}
\int_{\mathbb R}\log\phi_{\mu,t}(x)\,P_y(dx)
=
-\frac12\log(2\pi e\,V_y).
\end{equation}
Thus a different Gaussian mean and variance may be fitted
to each output group.

By \eqref{eq:selected-group-expectation}, the conditional average in
\eqref{eq:score-group} can be written in the original noise coordinate as
\[
\int_{\mathbb R}\log\phi_{\mu,t}(x)\,P_y(dx)
=
\sum_{s=\pm1}\int_{\mathbb R}
q_{s,y}(z)\phi(z)\log\phi_{\mu,t}(as+z)\,dz.
\]

Because the two output groups each have probability
$1/2$, the overall score for separate fitting is
\[
\frac12\mathcal L(X\mid Y=+1)
+
\frac12\mathcal L(X\mid Y=-1).
\]
The weights average the two group-specific scores
according to their population proportions.

\paragraph{Definition and interpretation of the gain.}
Define the Gaussian fitting gain per observation relative to
$r^0$ by
\begin{equation}\label{eq:Gdef}
G(r)
=
\frac12\sum_{y=\pm1}\mathcal L(X\mid Y=y)
-\mathcal L(X).
\end{equation}

Substituting the population score \eqref{eq:score-population} and the group scores \eqref{eq:score-group} into \eqref{eq:Gdef}
and writing $V_\pm=V_{\pm1}$ gives
\begin{equation}\label{eq:gain-before-cancellation}
\begin{aligned}
G
&=\frac12\log(2\pi e v)
  -\frac14\log(2\pi eV_+)-\frac14\log(2\pi eV_-)\\
&=\frac12\log v-\frac14\log(V_+V_-)
 =\frac14\log\!\left(\frac{v^2}{V_+V_-}\right).
\end{aligned}
\end{equation}
The gain is therefore larger when the product of the
two output variances is smaller relative to the square
of the original variance.

For the representative rule $r_s(z)=1/2$, the output
label is independent of the observation. Both output
groups then have the original distribution, so that
$V_+=V_-=v$ and $G=0$.

More generally, $G\geq0$: separate fitting always allows
the same Gaussian to be used in both groups, and hence
cannot perform worse than fitting one common Gaussian.
The theorem below states that, under sourcewise balance,
this improvement is bounded above by the information
cost $C$.

\paragraph{Distinction from Gaussian-mixture likelihood.}
The fitting criterion used here evaluates each observation
with the Gaussian assigned to its output group. For
fixed group-specific parameters, its population score is
\[
\mathbb E\!\left[
\log\phi_{\mu_Y,t_Y}(X)
\right],
\]
where the expectation is under the joint law of $(X,Y)$
induced by the original model and the selection rule.
This is not the marginal Gaussian-mixture score
\[
\mathbb E_{X\sim P_X}\!\left[
\log\left(
\frac12\phi_{\mu_+,t_+}(X)
+
\frac12\phi_{\mu_-,t_-}(X)
\right)
\right].
\]
In the first expression, the output label determines
which Gaussian evaluates the observation; in the second,
the label is marginalized inside the logarithm.

Our definition also excludes an output-label log-weight.
Including the fixed weight $1/2$ in the group-specific
joint density would add $\log(1/2)=-\log2$ to that score.
Such a convention must be accounted for separately when
comparing with another objective.

\paragraph{Why subtract $\mathcal L(X)$?}
For an admissible selection rule $r=(r_-,r_+)$, define
the optimized separate-fitting score by
\[
F(r):=
\frac12\sum_{y=\pm1}\mathcal L(X\mid Y=y).
\]
This score fits one Gaussian to each output group and
averages the two optimized scores according to the
group probabilities.

Let $r^0$ denote the representative selection rule
\[
r_s^0(z)=\frac12,
\qquad s\in\{-1,+1\}.
\]
Under this rule, the output label is a fair coin
independent of both the source and the observation.
Consequently, each output group has the original
distribution of $X$, and hence
\[
F(r^0)
=
\frac12\mathcal L(X)+\frac12\mathcal L(X)
=
\mathcal L(X).
\]
Therefore the fitting gain can equivalently be written as
\[
G(r)=F(r)-F(r^0)=F(r)-\mathcal L(X).
\]
Thus subtracting $\mathcal L(X)$ centers the fitting
score at the representative selection. It does not
change the number of output groups: there are two groups
in both cases, but under $r^0$ their distributions,
and therefore their optimal Gaussian fits, coincide.

\paragraph{Centering the fitting and counting terms
at the same reference.}
Define the population assignment entropy by
\[
h(r):=
\frac12\sum_{s=\pm1}
\int_{\mathbb R}H_b(r_s(z))\phi(z)\,dz,
\]
where $H_b$ is the binary entropy defined in \eqref{eq:binary-entropy}.
The integral averages over the original standard
Gaussian noise, and the outer weights average over
the two equally probable sources.
The definition of $C$ in \eqref{eq:C} gives the exact identity
\[
h(r)=\log2-C(r).
\]
Since $h(r^0)=\log2$ and $C(r^0)=0$, we have
\[
h(r)-h(r^0)=-C(r).
\]

We define the population objective functional $J$ by adding the
average within-group Gaussian log score $F(r)$ and the assignment
entropy $h(r)$:
\[
J(r):=F(r)+h(r).
\]
Its difference from the representative value is exactly
\begin{equation}\label{eq:objective-difference}
J(r)-J(r^0)
=
\bigl[F(r)-F(r^0)\bigr]
+
\bigl[h(r)-h(r^0)\bigr]
=
G(r)-C(r).
\end{equation}
Accordingly, the inequality $G\le C$ is equivalent to
$J(r)\le J(r^0)$ for this population objective functional.

The entropy $h(r)$ has the counting-rate interpretation
developed in Section~\ref{sec:counting}. However, the
identity \eqref{eq:objective-difference} does not by itself identify $J$ with
the full finite-sample variational objective discussed in Section~\ref{sec:counting}.
Such an identification requires a separate verification
of that objective's coefficients, constraints, fitting
terms, and approximation errors.

\section{Main result}\label{sec:main}
\begin{theorem}[Global information bound and unique optimizer]\label{thm:main}
For every $a\geq0$ and every admissible selection,
\begin{equation}\label{eq:main}
G\leq C.
\end{equation}
Equality holds if and only if
\begin{equation}\label{eq:representative}
r_s(z)=\frac12\quad\text{for standard Gaussian-almost every }z,
\qquad s=-1,+1.
\end{equation}
In particular,
\[
\sup_{r\text{ admissible}}(G-C)=0,
\]
and the optimizer is unique up to Gaussian-null sets.
\end{theorem}

In words, any admissible regrouping may improve the Gaussian fit, but that improvement cannot exceed its information cost. The only way to attain equality is to use a fair coin independent of both the source and the observation. ``Gaussian-almost every'' permits changes on sets of noise values having zero Gaussian probability; such changes do not alter any quantity in the theorem.
The proof is given in Sections~\ref{sec:proof} and~\ref{sec:equality}. No regularity of the functions $r_s$ beyond measurability is needed.

\section{Conditional moments and well-posedness}\label{sec:moments}
\paragraph{Purpose and roadmap.}
In this section, we show how to compute the Gaussian fitting gain $G(r)$ from the assignment rule $r=(r_-,r_+)$. The key step is to derive the two output-group variances from the conditional moments within each source. We first describe how selection changes the noise moments within each source, and then combine those moments to obtain the mean and variance of each output group. These identities will allow the proof to compare the fitting gain $G$ with the information cost $C$. We also verify that the variances are strictly positive and the differential entropies are finite, so that the logarithms and entropy comparisons used in that proof are well-defined. This is an exact calculation for every admissible selection, not an approximation or a restriction to a parametric family.

\paragraph{Conditioning on source and output labels.}
Recall that $S=s$ specifies the original source, whereas $Y=y$ specifies the output group after selection; both $s$ and $y$ take values in $\{-1,+1\}$. The observation is $X=aS+Z$, where the original noise $Z$ is standard Gaussian and independent of $S$. Conditioning on both $S=s$ and $Y=y$ therefore describes the selected observations from one particular source in one particular output group. Conditioning only on $Y=y$ combines the two sources in that output group. Sourcewise balance gives $\Prob(Y=y\mid S=s)=1/2$ and hence $\Prob(S=s\mid Y=y)=1/2$: each output group still contains the two sources in equal proportions, although its within-source noise distributions may have changed.

\paragraph{Source-specific and output-group moments.}
For each source $s\in\{-1,+1\}$, define the conditional noise moments in output group $+1$ using \eqref{eq:selected-source-law}:
\begin{equation}\label{eq:be}
\begin{aligned}
b_s&=\E[Z\mid S=s,Y=+1]
=2\int_{\R}z r_s(z)\phi(z)\,dz,\\
e_s&=\E[Z^2\mid S=s,Y=+1]-1
=2\int_{\R}z^2r_s(z)\phi(z)\,dz-1.
\end{aligned}
\end{equation}
The subtraction of $1$ makes $e_s$ a change relative to the
original second moment $\E[Z^2\mid S=s]=1$, rather than a second
moment itself. Both $b_s$ and $e_s$ vanish under the fair-coin rule
$r_s(z)=1/2$.

Because each output group receives half of each source,
the average of its two conditional second moments must
equal the original second moment:
\[
1
=
\frac12\mathbb E[Z^2\mid S=s,Y=+1]
+
\frac12\mathbb E[Z^2\mid S=s,Y=-1].
\]
Consequently, the second moments in the two output
groups are $1+e_s$ and $1-e_s$, respectively.
The same argument applied to the first moments gives
$b_s$ and $-b_s$. In compact form,
\begin{equation}\label{eq:source-conditional-moments}
\mathbb E[Z\mid S=s,Y=y]=yb_s,
\qquad
\mathbb E[Z^2\mid S=s,Y=y]=1+ye_s.
\end{equation}
Notice that $e_s$ describes a change in the second
moment, not directly in the variance: the conditional
mean need not be zero. The conditional variance is
therefore
\[
\operatorname{Var}(Z\mid S=s,Y=y)
=
1+ye_s-b_s^2.
\]

Set
\begin{equation}\label{eq:U}
U_{s,y}=\Var(Z\mid S=s,Y=y)=1+ye_s-b_s^2,
\qquad
\Pi_s=U_{s,+1}U_{s,-1}=(1-b_s^2)^2-e_s^2.
\end{equation}

The subscripts $+$ and $-$ below mean $+1$ and $-1$, respectively. Introduce aggregate moments
\begin{equation}\label{eq:aggregate}
m=\frac{b_++b_-}{2},\qquad
\delta=\frac{b_+-b_-}{2},\qquad
e=\frac{e_++e_-}{2},\qquad
d=2a\delta+e.
\end{equation}
The average $m$ combines the selected mean shifts of the two sources; $\delta$ records half their difference. The scalar $e$ averages their second-moment changes. By \eqref{eq:selected-group-expectation},
\[
\begin{aligned}
\E[X^2\mid Y=y]
&=\tfrac12\sum_{s=\pm1}\E[(as+Z)^2\mid S=s,Y=y]\\
&=\tfrac12\sum_{s=\pm1}\bigl(a^2+2as\,yb_s+1+ye_s\bigr)\\
&=v+y(2a\delta+e)=v+yd.
\end{aligned}
\]
Here $v=1+a^2=\E[X^2]$ is the variance of the original observation.
Taking $y=+1$ gives
\[
d=\E[X^2\mid Y=+1]-\E[X^2].
\]
Applying \eqref{eq:selected-group-expectation} also to $X=aS+Z$
and subtracting the squared conditional mean gives
\begin{equation}\label{eq:V}
\E[X\mid Y=y]=ym,\qquad
\E[X^2\mid Y=y]=v+yd,\qquad
V_y:=\Var(X\mid Y=y)=v+yd-m^2.
\end{equation}
Unlike $U_{s,y}$, which is a noise variance within
one source and one output group, $V_y$ is the variance of $X$
after the two sources have been combined in output group $y$.
Consequently,
\begin{equation}\label{eq:Gmom}
G=\frac12\log v-\frac14\log(V_+V_-)
=\frac12\log v-\frac14\log\bigl((v-m^2)^2-d^2\bigr).
\end{equation}

The formula says that the fitting gain is determined entirely by the product of the two output variances, compared with the square of the original variance. It also shows that only the two aggregate quantities $m$ and $d$ are needed to evaluate $G$.

For a probability density $f$, its differential entropy is $h(f)=-\int f(x)\log f(x)\,dx$, when this integral is well-defined. Unlike the binary entropy $H_b$, this is an entropy of a continuous distribution. The notation $h(Z\mid S=s,Y=y)$ means the differential entropy of that specific conditional density; there is no additional averaging over $s$ or $y$ in that notation.

\begin{lemma}[Positivity and finite entropies]\label{lem:wellposed}
For every admissible selection, all $U_{s,y}$ and $V_y$ are finite and strictly positive. All differential entropies used below are finite.
\end{lemma}
\begin{proof}
Write $\phi=\phi_{0,1}$. By \eqref{eq:selected-source-law}, the conditional density of $Z$ given $S=s,Y=y$ is $f_{s,y}(z)=2q_{s,y}(z)\phi(z)$.
Each is a probability density bounded above by $2\phi$. Its second moment is finite, and its variance is positive because an absolutely continuous probability measure cannot be concentrated at one point. The same conclusions hold for the finite mixtures giving $X\mid Y=y$.

Writing $t(z)=f_{s,y}(z)/\phi(z)$, we have
$\KL(f_{s,y}\|\phi)=\int_{\R} t(z)\log t(z)\,\phi(z)\,dz$.
Since $0\le t(z)\le 2$ and $t\log t$ is bounded on $[0,2]$ with
$0\log 0=0$, the integral is absolutely convergent.
Since $\int f_{s,y}\log\phi$ is finite, the identity
$\int f_{s,y}\log f_{s,y}=\KL(f_{s,y}\|\phi)+\int f_{s,y}\log\phi$
shows that each corresponding differential entropy is finite. Here differential entropy means $h(f)=-\int f\log f$.

For completeness, if $p$ is the density of $X$ and $g=\phi_{0,v}$, then $p/g$ is bounded. For $a>0$ this follows from the strictly negative quadratic coefficient in the log-ratio of either source Gaussian to $g$; for $a=0$, $p=g$. Each conditional density $p_y$ of $X\mid Y=y$ satisfies $p_y\leq2p$. Thus $p/g$ and $p_y/g$ have finite divergence and finite second moments, establishing the remaining entropy claims by the same argument.
\end{proof}
By \eqref{eq:U} and the strict positivity of both conditional variances,
\[
0<\min\{U_{s,+1},U_{s,-1}\}=1-b_s^2-|e_s|.
\]
Thus $|e_s|<1-b_s^2$ for every admissible rule. Equality would force one of the two conditional variances to vanish.

\section{Proof of the global bound}\label{sec:proof}

The proof has two steps. First, we bound the information cost from below using the noise variances within each source and output group. Second, we relate these noise variances to the output variances that determine the fitting gain. Together the two comparisons give the desired bound.
\begin{lemma}[Gaussian entropy bound for the information cost]\label{lem:entropy}
For every admissible assignment rule,
\begin{equation}\label{eq:costbound}
C\ge -\frac18\log(\Pi_+\Pi_-),
\qquad
\Pi_s=U_{s,+1}U_{s,-1}.
\end{equation}
\end{lemma}
\begin{proof}
Fix an admissible assignment rule $r$ and a source $s\in\{-1,+1\}$.
We first bound the information $I(Z;Y\mid S=s)$ in terms of the two
conditional noise variances $U_{s,+1}$ and $U_{s,-1}$, and then average
the resulting bounds over the two sources. By Lemma~\ref{lem:wellposed},
these variances are strictly positive and the differential entropies
used below are finite.

Let $f_{s,y}$ denote the conditional density of $Z$ given $S=s$ and
$Y=y$ under $r$, as given by \eqref{eq:selected-source-law}.
By sourcewise balance,
\begin{equation}\label{eq:source-noise-mixture}
\phi(z)=\frac12\sum_{y=\pm1}f_{s,y}(z).
\end{equation}
Using the definition of mutual information, the mixture identity
\eqref{eq:source-noise-mixture}, and $h(\phi)=\tfrac12\log(2\pi e)$,
we obtain
\[
\begin{aligned}
I(Z;Y\mid S=s)
&=\sum_{y=\pm1}\int_{\R}\frac12 f_{s,y}(z)
  \log\frac{\tfrac12 f_{s,y}(z)}{\tfrac12\phi(z)}\,dz\\
&=\frac12\sum_{y=\pm1}\KL(f_{s,y}\|\phi)\\
&=\frac12\sum_{y=\pm1}\int_{\R} f_{s,y}(z)\log f_{s,y}(z)\,dz
  -\int_{\R}\phi(z)\log\phi(z)\,dz\\
&=\frac12\log(2\pi e)-\frac12\sum_{y=\pm1}h(f_{s,y}).
\end{aligned}
\]

To bound each $h(f_{s,y})$, write $f=f_{s,y}$, let $\mu$ be its mean,
and let $U=U_{s,y}$ be its variance. Let $g$ be the Gaussian density
with mean $\mu$ and variance $U$. Then
\[
\begin{aligned}
0\le \KL(f\|g)
&=-h(f)-\int_{\R}f(z)\log g(z)\,dz\\
&=-h(f)+\frac12\log(2\pi U)
  +\frac{1}{2U}\int_{\R}(z-\mu)^2f(z)\,dz\\
&=-h(f)+\frac12\log(2\pi eU),
\end{aligned}
\]
where the last equality follows because the integral is $U$. Hence
$h(f_{s,y})\le \tfrac12\log(2\pi eU_{s,y})$.

The two conditional entropies are subtracted in the expression for
mutual information, so their upper bounds give a lower bound:
\[
\begin{aligned}
I(Z;Y\mid S=s)
&\ge \frac12\log(2\pi e)
  -\frac14\sum_{y=\pm1}\log(2\pi eU_{s,y})\\
&=-\frac14\log\bigl(U_{s,+1}U_{s,-1}\bigr)
=-\frac14\log\Pi_s.
\end{aligned}
\]
Finally, the two sources have equal probability. Therefore
\[
C=I(Z;Y\mid S)
=\frac12\sum_{s=\pm1}I(Z;Y\mid S=s)
\ge -\frac18\log(\Pi_+\Pi_-).
\]
This proves the lemma.
\end{proof}

For symmetric matrices $A,B$, write $A\preceq B$ if $B-A$ is positive semidefinite. Let $I_2$ be the $2\times2$ identity matrix, and let $u^\top$ denote transpose.
The next lemma compares the variance of a projection with the determinant of a two-dimensional covariance matrix. The determinant measures the product of variance scales in two independent directions. A bound on the average covariance prevents both matrices from being too large in the direction perpendicular to the chosen projection.

\begin{lemma}[A two-dimensional determinant inequality]\label{lem:matrix}
Let $A,B$ be symmetric positive-definite $2\times2$ matrices such that $(A+B)/2\preceq I_2$. For every unit vector $u\in\R^2$,
\begin{equation}\label{eq:matrix}
(u^\top Au)(u^\top Bu)\geq\det A\det B.
\end{equation}
\end{lemma}
\begin{proof}
Choose a unit vector $w$ orthogonal to $u$. In the orthonormal basis $(u,w)$,
\begin{equation}\label{eq:schur-bound}
\frac{\det A}{u^\top Au}
=w^\top Aw-\frac{(u^\top Aw)^2}{u^\top Au}\leq w^\top Aw.
\end{equation}
The same identity \eqref{eq:schur-bound} holds with $B$ in place of $A$. All terms are positive, so
\begin{equation}\label{eq:matrix-chain}
\frac{\det A\det B}{(u^\top Au)(u^\top Bu)}
\leq(w^\top Aw)(w^\top Bw)
\leq\left(w^\top\frac{A+B}{2}w\right)^2\leq1.
\end{equation}
The middle inequality in \eqref{eq:matrix-chain} is the arithmetic--geometric mean inequality.
\end{proof}

\begin{proposition}[Conditional variance product]\label{prop:product}
Every admissible selection satisfies
\begin{equation}\label{eq:product}
V_+V_-\geq v^2\sqrt{\Pi_+\Pi_-}.
\end{equation}
\end{proposition}
\begin{proof}
Let $M_y$ be the covariance matrix of $(S,Z)^\top$ conditional on $Y=y$.
By Lemma~\ref{lem:sourcewise-balance-independence}, each source has
conditional probability $1/2$ given $Y=y$. Since $S\in\{-1,+1\}$, it
follows that $\E[S\mid Y=y]=0$ and $\Var(S\mid Y=y)=1$.

Averaging the source-specific conditional noise moments in
\eqref{eq:source-conditional-moments} over the two sources gives
\[
\begin{aligned}
\E[Z\mid Y=y]&=\frac{y}{2}(b_++b_-)=ym,\\
\E[Z^2\mid Y=y]&=1+\frac{y}{2}(e_++e_-)=1+ye.
\end{aligned}
\]
For the mixed moment, the contribution from source $S=-1$ enters with a
minus sign:
\[
\E[SZ\mid Y=y]
=\frac12\,\E[Z\mid S=+1,Y=y]
-\frac12\,\E[Z\mid S=-1,Y=y]
=y\delta.
\]
Here $m$, $e$, and $\delta$ are as defined in \eqref{eq:aggregate}.
Because $\E[S\mid Y=y]=0$, this mixed moment equals
$\operatorname{Cov}(S,Z\mid Y=y)$. Using the first two conditional moments
above, we obtain
\[
\Var(Z\mid Y=y)
=\E[Z^2\mid Y=y]-\bigl(\E[Z\mid Y=y]\bigr)^2
=(1+ye)-(ym)^2
=1+ye-m^2,
\]
where the last equality uses $y^2=1$. Therefore,
\begin{equation}\label{eq:M}
M_y=\begin{pmatrix}1&y\delta\\y\delta&1+ye-m^2\end{pmatrix},
\qquad
\frac{M_++M_-}{2}=\begin{pmatrix}1&0\\0&1-m^2\end{pmatrix}\preceq I_2.
\end{equation}
These matrices are positive definite. Indeed, if a nonzero linear combination of $S$ and $Z$ had zero conditional variance, then, if the coefficient of $Z$ were nonzero, $Z$ would be constant within each source conditional on $Y=y$, contradicting Lemma~\ref{lem:wellposed}. If that coefficient were zero, it would contradict $\Var(S\mid Y=y)=1$.

Set $u=(a,1)^\top/\sqrt v$. Since $M_y$ is the conditional covariance
matrix of $(S,Z)^\top$ given $Y=y$, the quadratic form $u^\top M_yu$ is the
conditional variance of the corresponding linear combination. Using
$X=aS+Z$, we obtain
\[
\begin{aligned}
u^\top M_yu
&=\Var\!\left(u^\top(S,Z)^\top\mid Y=y\right)\\
&=\Var\!\left(\frac{X}{\sqrt v}\,\middle|\,Y=y\right)\\
&=\frac{\Var(X\mid Y=y)}{v}
=\frac{V_y}{v}.
\end{aligned}
\]
Applying Lemma~\ref{lem:matrix} with this $u$ gives
\[
\frac{V_+V_-}{v^2}\geq\det M_+\det M_-.
\]
Also, because $(b_+^2+b_-^2)/2=m^2+\delta^2$,
\[
\det M_y=1+ye-m^2-\delta^2
=\frac{U_{+,y}+U_{-,y}}2.
\]
Applying the arithmetic--geometric mean inequality separately for each $y$ yields
\[
\det M_+\det M_-
\geq\sqrt{U_{+,+}U_{-,+}U_{+,-}U_{-,-}}
=\sqrt{\Pi_+\Pi_-}.
\]
This proves \eqref{eq:product}.
\end{proof}

\begin{proof}[Proof of the inequality in Theorem~\ref{thm:main}]
Substituting the population score \eqref{eq:score-population} and the group scores \eqref{eq:score-group} into the definition of $G$ in \eqref{eq:Gdef} gives
\[
G=\frac12\log(2\pi e v)-\frac14\log(2\pi eV_+)-\frac14\log(2\pi eV_-)
=\frac12\log v-\frac14\log(V_+V_-).
\]
Proposition~\ref{prop:product} gives $V_+V_-\geq v^2\sqrt{\Pi_+\Pi_-}$. Since the logarithm of this product enters with a negative coefficient, this lower bound gives the first inequality below. The entropy bound in Lemma~\ref{lem:entropy} gives $-\tfrac18\log(\Pi_+\Pi_-)\leq C$.
\begin{equation}\label{eq:global-chain}
G\leq\frac12\log v-\frac14\log\bigl(v^2\sqrt{\Pi_+\Pi_-}\bigr)
=-\frac18\log(\Pi_+\Pi_-)\leq C.
\end{equation}
The rule $r_s\equiv1/2$ has $G=C=0$, so the supremum is zero.
\end{proof}

\section{Equality and uniqueness}\label{sec:equality}
\subsection{Positive separation}
Suppose $a>0$. Our goal is to show that equality $G=C$ is possible only
for the fair-coin rule, $r_s(z)=1/2$ for Gaussian-almost every $z$ and
both $s$. To prove this, we examine when the inequalities in
\eqref{eq:matrix-chain} become equalities. These conditions give first
$m=0$ and then $\delta=e=0$. By \eqref{eq:aggregate} and \eqref{eq:V},
these identities give $V_+=V_-=v$, so \eqref{eq:Gmom} gives $G=0$.
The assumption $G=C$ then gives $C=0$, which forces the fair-coin rule
by \eqref{eq:C}.

Assume now that $G=C$. We first show that $m=0$. By \eqref{eq:global-chain},
\[
G\leq -\frac18\log(\Pi_+\Pi_-)\leq C.
\]
Since $G=C$, the middle term in \eqref{eq:global-chain} must equal $G$:
\[
-\frac18\log(\Pi_+\Pi_-)-G=0.
\]
Using the formula for $G$ in \eqref{eq:Gmom}, we can write this difference as
\[
0=-\frac18\log(\Pi_+\Pi_-)-G
  =\frac14\log\!\left(
    \frac{V_+V_-}{v^2\sqrt{\Pi_+\Pi_-}}
  \right).
\]
The logarithm is zero only when its argument is $1$. Thus $V_+V_-$ equals
 the lower bound in \eqref{eq:product}, that is,
\[
\frac{V_+V_-}{v^2}=\sqrt{\Pi_+\Pi_-}.
\]
In the proof of Proposition~\ref{prop:product}, the matrix bound
\eqref{eq:matrix-chain} and the arithmetic--geometric mean bound on
$\det M_+\det M_-$ gave
\[
\frac{V_+V_-}{v^2}
\geq \det M_+\det M_-
\geq \sqrt{\Pi_+\Pi_-}.
\]
The two endpoints are now equal, so $\det M_+\det M_-=V_+V_-/v^2$.

Now apply the matrix chain \eqref{eq:matrix-chain} with $A=M_+$,
$B=M_-$, and $u=(a,1)^\top/\sqrt v$. Using $u^\top M_yu=V_y/v$ from the
proof of Proposition~\ref{prop:product}, the leftmost term in
\eqref{eq:matrix-chain} is
\[
\frac{\det M_+\det M_-}{(u^\top M_+u)(u^\top M_-u)}
=\frac{\det M_+\det M_-}{V_+V_-/v^2}=1.
\]
The rightmost term in \eqref{eq:matrix-chain} is also $1$. Hence all its
inequalities are equalities. In particular, the last inequality gives
\[
\left(w^\top\frac{M_++M_-}{2}w\right)^2=1,
\]
where $w$ is a unit vector orthogonal to $u$. The quadratic form is
positive, so it equals $1$. Taking $w=(1,-a)^\top/\sqrt v$ and using
$(M_++M_-)/2=\operatorname{diag}(1,1-m^2)$ from \eqref{eq:M}, we obtain
\[
1=w^\top\frac{M_++M_-}{2}w
=\frac{1+a^2(1-m^2)}{v}
=1-\frac{a^2m^2}{v}.
\]
Since $a>0$, this gives $m=0$.

Equality in the middle inequality of \eqref{eq:matrix-chain} requires
$w^\top M_+w=w^\top M_-w$. Substituting the matrices from \eqref{eq:M}
and using $m=0$ gives
\begin{equation}\label{eq:positive-middle-equality}
-2a\delta+a^2e=0.
\end{equation}
Equality in the first inequality of \eqref{eq:matrix-chain} requires
that the subtracted term in \eqref{eq:schur-bound} vanish for $A=M_+$.
Thus $u^\top M_+w=0$, which, using \eqref{eq:M}, gives
\begin{equation}\label{eq:positive-schur-equality}
(1-a^2)\delta-ae=0.
\end{equation}
Since $a>0$, dividing \eqref{eq:positive-middle-equality} by $a$ gives
$ae=2\delta$. Substituting this into \eqref{eq:positive-schur-equality}
yields $-(1+a^2)\delta=0$, so $\delta=0$.
Equation~\eqref{eq:positive-middle-equality} then gives $e=0$. Hence
$d=0$ by \eqref{eq:aggregate}, $V_+=V_-=v$ by \eqref{eq:V}, and $G=0$ by
\eqref{eq:Gmom}. Since $G=0$ and we assumed $G=C$, it follows that $C=0$.
In \eqref{eq:C}, $C$ is the average of two nonnegative integrals, one for
each source $s$. Hence both integrals vanish. For each $s$, the integrand
with respect to the Gaussian measure $\phi(z)\,dz$ is the
Kullback--Leibler divergence from $\operatorname{Bernoulli}(r_s(z))$ to
$\operatorname{Bernoulli}(1/2)$. Because this divergence is nonnegative,
a zero integral implies that it vanishes for Gaussian-almost every $z$.
The divergence vanishes only when the two Bernoulli laws coincide. Thus
$r_s(z)=1/2$ for Gaussian-almost every $z$, for both sources.

\subsection{Zero separation}
We record the elementary rigidity fact needed in the coincident-source case.
\begin{lemma}[A balanced Gaussian decomposition is trivial]\label{lem:rigidity}
If a standard Gaussian law is the equal mixture of two nondegenerate Gaussian laws, then both laws are standard Gaussian.
\end{lemma}
\begin{proof}
Suppose $\Normal(0,1)=\tfrac12\Normal(\mu_1,t_1)+\tfrac12\Normal(\mu_2,t_2)$ with $t_i>0$. Equality of moment-generating functions gives, for all real $q$,
\[
1=\frac12\sum_{i=1}^2\exp\left(\mu_iq+\frac{t_i-1}{2}q^2\right).
\]
Each summand is bounded by $2$ on the real line. Thus $t_i\leq1$, and $t_i=1$ forces $\mu_i=0$. If both variances were less than $1$, the right side would tend to zero as $q\to+\infty$, a contradiction. At least one component is therefore standard Gaussian; subtracting its contribution shows that the other is also standard Gaussian.
\end{proof}

Let $p_X$ be the marginal density of $X$, and let $p_y$ be the
conditional density of $X$ given $Y=y$. By balance, $\Pr(Y=y)=1/2$
for $y=\pm1$. Thus the law of total probability gives
\[
p_X(x)=\frac{p_{+1}(x)+p_{-1}(x)}{2}.
\]
Starting from the definition of mutual information and splitting the
logarithm, we obtain
\[
\begin{aligned}
I(X;Y)
&=\frac12\sum_{y=\pm1}\int_{\mathbb R}
p_y(x)\log\frac{p_y(x)}{p_X(x)}\,dx\\
&=-\frac12\sum_{y=\pm1}h(X\mid Y=y)
-\int_{\mathbb R}\underbrace{\frac{p_{+1}(x)+p_{-1}(x)}{2}}_{p_X(x)}
\log p_X(x)\,dx\\
&=h(X)-\frac12\sum_{y=\pm1}h(X\mid Y=y).
\end{aligned}
\]
The marginal-density identity is used in the second line: since
$\log p_X(x)$ does not depend on $y$, the two conditional densities can
be averaged before integration. This calculation does not require $a=0$.
In the zero-separation case, $X=Z\sim\Normal(0,1)$ and $v=1$, so
$h(X)=\tfrac12\log(2\pi e)$, where $e=\exp(1)$. To compare the fitting
 gain with mutual information, write the optimized Gaussian scores in
\eqref{eq:Gdef} before canceling the constants:
\[
\begin{aligned}
G&=\tfrac12\log(2\pi e)
   -\tfrac12\sum_{y=\pm1}\tfrac12\log(2\pi e V_y),\\
I(X;Y)&=\tfrac12\log(2\pi e)
   -\tfrac12\sum_{y=\pm1}h(X\mid Y=y).
\end{aligned}
\]
The conditional laws $X\mid Y=y$ need not be Gaussian. Here $h(X\mid Y=y)$ is the differential entropy of the actual conditional law, while $\tfrac12\log(2\pi e V_y)$ is that of the Gaussian with variance $V_y$. The Gaussian maximum-entropy property gives $h(X\mid Y=y)\leq\tfrac12\log(2\pi e V_y)$, with equality exactly when the conditional law is Gaussian. Since these terms are subtracted, $G\leq I(X;Y)$. Independently, \eqref{eq:Cchain} gives $C=I(X;Y)+I(S;Y\mid X)\geq I(X;Y)$. Thus
\begin{equation}\label{eq:zero-separation-chain}
G\leq I(X;Y)\leq C.
\end{equation}
If $G=C$, both inequalities in \eqref{eq:zero-separation-chain} are equalities. In particular, both conditional laws $X\mid Y=y$ must be Gaussian. Their equal mixture is the marginal law of $X$, namely $\Normal(0,1)$. Lemma~\ref{lem:rigidity} therefore implies that both conditional laws are $\Normal(0,1)$. Thus $X$ and $Y$ are independent and $I(X;Y)=0$. The equalities in \eqref{eq:zero-separation-chain} now give $G=C=0$. By \eqref{eq:C}, it is the vanishing of $C$ that forces $r_s(z)=1/2$ for Gaussian-almost every $z$ for each source $s$. This completes the proof of Theorem~\ref{thm:main}.

\section{Exact information decomposition}\label{sec:decomposition}

In this section, we derive an exact expression for the difference $G-C$
between the Gaussian fitting gain and the information cost. We compare
the non-Gaussianity of the original law of $X$ with the average
non-Gaussianity of the two conditional laws $X\mid Y=y$, measuring each
by its KL divergence to the Gaussian with the same mean and variance.
We show that $G-C$ equals the original non-Gaussianity minus this average
and minus $I(S;Y\mid X)$, the information that the output label $Y$
provides about the source $S$ beyond what is already known from $X$.
The bound $G\leq C$ then implies that any reduction in average
non-Gaussianity is at most $I(S;Y\mid X)$.
Let $P$ be the law of $X$ and $P_y$ the law of $X\mid Y=y$. Define
\begin{align}
D_0&=\KL(P\|\Normal(0,v)),\label{eq:divergence-original}\\
D_y&=\KL(P_y\|\Normal(ym,V_y)).\label{eq:divergence-group}
\end{align}

The number $D_0$ measures the non-Gaussianity of the original mixture, and $D_y$ measures the non-Gaussianity within output group $y$. They vanish exactly when the respective distributions are their moment-matching Gaussians.
These quantities are finite by the density and moment bounds in Lemma~\ref{lem:wellposed}.
\begin{proposition}[Non-Gaussianity decomposition]\label{prop:decomp}
For every admissible selection,
\begin{equation}\label{eq:decomp}
G-C=D_0-\frac{D_++D_-}{2}-I(S;Y\mid X).
\end{equation}
Consequently,
\[
\frac{D_++D_-}{2}+I(S;Y\mid X)\geq D_0.
\]
\end{proposition}
\begin{proof}
For any absolutely continuous law $Q$ with mean $\mu$ and finite positive variance $t$, the Kullback--Leibler (KL) divergence from $Q$ to its moment-matching Gaussian is
\begin{equation}\label{eq:gaussian-divergence}
\KL(Q\|\Normal(\mu,t))=\frac12\bigl[\log(2\pi t)+1\bigr]-h(Q).
\end{equation}
To see this, let $q$ be the density of $Q$ and let $g$ be the density of
$\Normal(\mu,t)$. Since
\[
\log g(x)=-\frac12\log(2\pi t)-\frac{(x-\mu)^2}{2t},
\]
we have
\[
\int_{\mathbb R}q(x)\log g(x)\,dx
=-\frac12\log(2\pi t)
-\frac{1}{2t}\int_{\mathbb R}(x-\mu)^2q(x)\,dx
=-\frac12\log(2\pi t)-\frac12.
\]
The same value is obtained under $\Normal(\mu,t)$, since its second moment
about $\mu$ is also $t$. Hence
\[
\int_{\mathbb R}q(x)\log g(x)\,dx
=\int_{\mathbb R}g(x)\log g(x)\,dx=-h(\Normal(\mu,t)).
\]
Splitting the logarithm in the definition of KL divergence therefore gives
\[
\begin{aligned}
\KL(Q\|\Normal(\mu,t))
&=\int_{\mathbb R}q(x)\log q(x)\,dx
-\int_{\mathbb R}q(x)\log g(x)\,dx\\
&=h(\Normal(\mu,t))-h(Q).
\end{aligned}
\]
Applying \eqref{eq:gaussian-divergence} with the moment-matching Gaussians
$\Normal(0,v)$ for $P$ in \eqref{eq:divergence-original} and
$\Normal(ym,V_y)$ for $P_y$ in \eqref{eq:divergence-group} gives
\[
\frac12\bigl[\log(2\pi v)+1\bigr]=h(X)+D_0,
\qquad
\frac12\bigl[\log(2\pi V_y)+1\bigr]=h(X\mid Y=y)+D_y.
\]
Substituting these expressions into the first line of \eqref{eq:gain-before-cancellation} gives
\begin{equation}\label{eq:gain-decomposition}
\begin{aligned}
G&=h(X)+D_0-\frac12\sum_{y=\pm1}\bigl[h(X\mid Y=y)+D_y\bigr]\\
&=\underbrace{h(X)-\frac12\sum_{y=\pm1}h(X\mid Y=y)}_{I(X;Y)}
+D_0-\frac{D_++D_-}{2}\\
&=I(X;Y)+D_0-\frac{D_++D_-}{2}.
\end{aligned}
\end{equation}
The identification in the second line uses the entropy identity for mutual
information and the balance condition $\Prob(Y=y)=1/2$. No assumption of
zero separation is needed.
Subtract \eqref{eq:Cchain} from \eqref{eq:gain-decomposition} to obtain \eqref{eq:decomp}. The last inequality follows from Theorem~\ref{thm:main}.
\end{proof}
Thus any reduction in average non-Gaussianity of the output groups is limited by the conditional information about the source induced by the selection.

\section{Moment reduction and the convex information problem}\label{sec:convex}

The main theorem settles the global comparison between the Gaussian
fitting gain and the information cost. Here we ask a different question:
among admissible selection rules that produce prescribed output moments,
which ones minimize the information cost? As discussed in the introduction,
this is an instance of Csisz\'ar's information-projection problem~\cite{csiszar}:
the objective is the Kullback--Leibler divergence from the joint law induced
by the selection rule to the reference law under which the output label is
assigned by an independent fair coin. We formulate this convex problem
without restricting the class of selection rules, and then explain how
logistic--quadratic rules arise from the moment constraints.

Let $\mathcal D\subset\R^2$ be the set of attainable pairs $(m,d)$ under admissible selections.

An attainable pair is one actually produced by some admissible measurable rule, rather than an arbitrary pair of real numbers. Let $P_0$ denote the original joint law of the source label $S$ and the noise $Z$, before assignment to the output groups. Since $S$ is uniform on $\{-1,+1\}$ and independent of the standard Gaussian noise $Z$,
\[
P_0(S=s,Z\in dz)=\frac12\phi(z)\,dz,\qquad s=\pm1,
\]
where $\phi$ is the standard Gaussian density. Thus, for any integrable function $u$,
\[
\Ezero[u(S,Z)]=\frac12\sum_{s=\pm1}\int_{\mathbb R}u(s,z)\phi(z)\,dz.
\]
The law $P_0$ does not depend on the assignment rule $r$; the original marginal law of $X$ is obtained by setting $X=aS+Z$ under $P_0$.

For any $f$ integrable under the original law of $X$, conditioning on $(S,Z)$ gives
\[
\mathbb E[f(X)\mid Y=+1]
=\frac{\Ezero[f(aS+Z)r_S(Z)]}{\Pr(Y=+1)}
=2\,\Ezero[f(aS+Z)r_S(Z)],
\]
where the factor $2$ follows from balance. Subtracting the original expectation yields
\[
\mathbb E[f(X)\mid Y=+1]-\Ezero[f(aS+Z)]
=2\,\Ezero\!\left[f(aS+Z)\left(r_S(Z)-\frac12\right)\right].
\]
Taking $f(x)=x$ and $f(x)=x^2$ gives the following expressions for $m$ and $d$, respectively. Thus $m$ and $d$ measure changes in the first and second moments relative to the original population; $d$ is not a change in variance.
\begin{equation}\label{eq:momentlinear}
m=2\Ezero\left[(aS+Z)\left(r_S(Z)-\frac12\right)\right],\qquad
d=2\Ezero\left[(aS+Z)^2\left(r_S(Z)-\frac12\right)\right].
\end{equation}
For $(m,d)\in\mathcal D$, define
\[
C_{\min}(m,d)=\inf\{C(r):r\text{ is admissible and satisfies \eqref{eq:momentlinear}}\}.
\]

Here $C(r)$ means the information cost evaluated for rule $r$. Thus $C_{\min}(m,d)$ is the least cost compatible with the prescribed moments. An infimum is used because this definition alone does not assert the existence of a minimizing rule.
\begin{proposition}[Two-moment reduction]\label{prop:reduction}
The set $\mathcal D$ is convex, $C_{\min}$ is convex on $\mathcal D$, and
\[
\sup_r(G(r)-C(r))
=\sup_{(m,d)\in\mathcal D}\left\{\frac12\log v-\frac14\log((v-m^2)^2-d^2)-C_{\min}(m,d)\right\}=0.
\]
\end{proposition}
\begin{proof}
Let $\mathcal R$ be the set of admissible selection rules and write
$M(r)=(m(r),d(r))$ for the moment pair produced by $r$. The set of
attainable pairs is $\mathcal D=M(\mathcal R)$. For each fixed
$u\in\mathcal D$, define
\[
\mathcal R_u=\{r\in\mathcal R:M(r)=u\},
\qquad C_{\min}(u)=\inf_{r\in\mathcal R_u}C(r).
\]
Thus the infimum is taken over selection rules, not over moment pairs:
$u$ is held fixed while $r$ varies among all rules that produce $u$.

Take $u_1,u_2\in\mathcal D$ and choose $r_i\in\mathcal R_{u_i}$ for
$i=1,2$. For $\theta\in[0,1]$, define the combined rule pointwise by
\[
r_{\theta,s}(z)=\theta r_{1,s}(z)+(1-\theta)r_{2,s}(z).
\]
This rule is measurable and takes values in $[0,1]$. It also preserves
 the sourcewise balance constraints: for each $s$, the integral of
$r_{\theta,s}$ against $\phi(z)\,dz$ is the weighted average of two
integrals, both equal to $1/2$. Thus $r_\theta$ is admissible.
By the moment formulas \eqref{eq:momentlinear},
\[
M(r_\theta)=\theta u_1+(1-\theta)u_2=:u_\theta.
\]
Hence $u_\theta$ is attainable, which proves that $\mathcal D$ is convex.

To prove that $C_{\min}$ is convex, fix $\varepsilon>0$ and choose the
 two rules above so that
\[
C(r_i)\le C_{\min}(u_i)+\varepsilon,\qquad i=1,2.
\]
By \eqref{eq:C}, the cost can be written as
$C(r)=\Ezero[c(r_S(Z))]$, where
\[
c(p)=p\log(2p)+(1-p)\log(2(1-p)).
\]
For $0<p<1$,
\[
c''(p)=\frac1p+\frac1{1-p}>0.
\]
The continuous extension of $c$ to the endpoints is therefore convex on
$[0,1]$. For each fixed $s,z$, applying this convexity to the two
probabilities $r_{1,s}(z)$ and $r_{2,s}(z)$ gives
\[
c(r_{\theta,s}(z))\le
\theta c(r_{1,s}(z))+(1-\theta)c(r_{2,s}(z)).
\]
Taking expectations under the same law $P_0$ on both sides gives
\[
C(r_\theta)\le\theta C(r_1)+(1-\theta)C(r_2).
\]
Here $P_0$ is the original joint law of $(S,Z)$ and does not depend on
 the selection rule. This inequality follows from pointwise convexity
and integration alone; it does not use any convexity property of $C_{\min}$.

Since $M(r_\theta)=u_\theta$, the rule $r_\theta$ belongs to
$\mathcal R_{u_\theta}$, so its cost is an upper bound on the infimum
 over that family. Combining this observation with the preceding
inequality and the choice of $r_1,r_2$ gives
\[
\begin{aligned}
C_{\min}(u_\theta)&\le C(r_\theta)\\
&\le \theta C(r_1)+(1-\theta)C(r_2)\\
&\le \theta C_{\min}(u_1)+(1-\theta)C_{\min}(u_2)+\varepsilon.
\end{aligned}
\]
Letting $\varepsilon\downarrow0$ proves convexity of $C_{\min}$.
No minimizing rule needs to exist for this argument.

Finally, by \eqref{eq:Gmom}, every rule in $\mathcal R_u$ has the same
fitting gain, namely
\[
g(u)=\frac12\log v-\frac14\log\bigl((v-m^2)^2-d^2\bigr),
\qquad u=(m,d).
\]
Thus, for a fixed pair $u$, maximizing $G(r)-C(r)$ over $\mathcal R_u$
amounts to taking the infimum of $C(r)$ over that family:
\[
\sup_{r\in\mathcal R_u}\{G(r)-C(r)\}
=g(u)-\inf_{r\in\mathcal R_u}C(r)
=g(u)-C_{\min}(u).
\]
Every admissible rule belongs to the family corresponding to its own
moment pair. Taking the supremum over all attainable pairs therefore
 gives the claimed two-moment reduction. By Theorem~\ref{thm:main},
$G(r)-C(r)\le 0$ for every admissible rule. The fair-coin rule
$r_s(z)=1/2$ has $m=d=0$ and $G=C=0$, so both suprema equal zero.
\end{proof}

The logistic function turns any real score into a probability between zero and one. In the rule below, $\alpha_s$ is a source-specific intercept, $\beta$ weights the observed value, and $\gamma$ weights its square. The statement is an optimality certificate for a rule of this form if it satisfies the required constraints, not a universal representation theorem.

The following certificate is a binary instance of the information-projection
principle for linear constraints; see Csisz\'ar~\cite[Theorem~3.1]{csiszar}.
Here the sourcewise balance and the first two moment constraints give
the features that appear in the log-odds of the selection rule.

\begin{proposition}[Logistic--quadratic certificate]\label{prop:logistic}
Let $\sigma(t)=(1+e^{-t})^{-1}$. Suppose finite real numbers $\alpha_+,\alpha_-,\beta,\gamma$ give a rule
\begin{equation}\label{eq:logistic}
r_s(z)=\sigma\bigl(\alpha_s+\beta(sa+z)+\gamma(sa+z)^2\bigr)
\end{equation}
that is admissible and has prescribed aggregate moments $(m,d)$. Then this rule minimizes $C$ among all admissible rules having those same moments, and the minimizer is unique up to null sets.
\end{proposition}
\begin{proof}
Set $f(t)=t\log(2t)+(1-t)\log(2(1-t))$. On $(0,1)$,
$f'(t)=\log(t/(1-t))$, and $f$ is strictly convex.
The derivative $f'(p)$ is taken with respect to the assignment probability
$p$, not with respect to the observation $x$. To evaluate this derivative
at the proposed rule \eqref{eq:logistic}, fix $s,z$ and write $x=as+z$ and
$t=\alpha_s+\beta x+\gamma x^2$. By the definition of the logistic function,
\[
p=r_s(z)=\frac{e^t}{1+e^t},\qquad 1-p=\frac{1}{1+e^t}.
\]
Thus the odds are $p/(1-p)=e^t$. Since $f'(p)=\log\bigl(p/(1-p)\bigr)$,
we obtain
\[
f'(r_s(z))=\log(e^t)=t=\alpha_s+\beta x+\gamma x^2.
\]
Equivalently,
\[
f'(r_S(Z))=\alpha_S+\beta X+\gamma X^2.
\]
The assignment probability is the logistic transform of the quadratic
score, whereas the derivative of the cost evaluated at that probability
recovers the score itself.
Let $\widetilde r$ be any admissible rule with the same moments as $r$.
By convexity, for each $s\in\{-1,+1\}$ and $z\in\mathbb R$,
\[
f(\widetilde r_s(z))-f(r_s(z))
\geq f'(r_s(z))\bigl(\widetilde r_s(z)-r_s(z)\bigr).
\]
For each fixed $s$, multiply both sides by the standard Gaussian density
$\phi(z)$ and integrate over $z$. Then take the average of the two resulting
inequalities, one for $s=+1$ and one for $s=-1$. This gives
\[
\begin{aligned}
C(\widetilde r)-C(r)
&=\frac12\sum_{s=\pm1}\int_{\mathbb R}
  \bigl[f(\widetilde r_s(z))-f(r_s(z))\bigr]\phi(z)\,dz\\
&\geq\frac12\sum_{s=\pm1}\int_{\mathbb R}
  f'(r_s(z))\bigl(\widetilde r_s(z)-r_s(z)\bigr)\phi(z)\,dz.
\end{aligned}
\]
The last sum is an expectation under the original law of $(S,Z)$:
$S$ is uniform on $\{-1,+1\}$ and $Z$ is independently standard Gaussian.
Substituting $f'(r_s(z))=\alpha_s+\beta(as+z)+\gamma(as+z)^2$
and writing $X=aS+Z$, we obtain
\[
C(\widetilde r)-C(r)
\geq
\Ezero\!\left[
(\alpha_S+\beta X+\gamma X^2)
(\widetilde r_S(Z)-r_S(Z))
\right].
\]
The expectation on the right is zero: the term with $\alpha_S$ vanishes
by balance within each source, and the terms with $X$ and $X^2$ vanish
because the two rules have the same prescribed moments.
To see why the first-order term vanishes, set
$\Delta=\widetilde r_S(Z)-r_S(Z)$ and write
\[
\Ezero\!\left[(\alpha_S+\beta X+\gamma X^2)\Delta\right]
=\Ezero[\alpha_S\Delta]+\beta\,\Ezero[X\Delta]
+\gamma\,\Ezero[X^2\Delta].
\]
Each term vanishes because of a specific constraint. First, both rules
satisfy the sourcewise balance constraint \eqref{eq:balance}. Thus, for
 each $s=\pm1$,
\[
\Ezero[\Delta\mid S=s]
=\int_{\mathbb R}\bigl(\widetilde r_s(z)-r_s(z)\bigr)\phi(z)\,dz
=\frac12-\frac12=0.
\]
Since $\alpha_S$ depends only on $S$, conditioning on $S$ gives
$\Ezero[\alpha_S\Delta]=0$.

Next, subtracting the moment formulas in \eqref{eq:momentlinear} for the
 two rules gives
\[
\begin{aligned}
2\Ezero[X\Delta]&=m(\widetilde r)-m(r)=0,\\
2\Ezero[X^2\Delta]&=d(\widetilde r)-d(r)=0.
\end{aligned}
\]
The last equalities hold because the two rules are required to produce
 the same prescribed pair $(m,d)$, not because $m$ or $d$ is zero. Hence
 the entire first-order term vanishes, and the supporting-line inequality
 gives $C(\widetilde r)\ge C(r)$ for every admissible competitor with
 those moments. Strict convexity yields uniqueness.
\end{proof}
\begin{remark}
The proposition gives a sufficient condition for optimality. For a
prescribed pair $(m,d)$, if a logistic--quadratic rule with finite
coefficients satisfies the balance and moment constraints, then it is
the unique minimizer of $C$, up to null sets. The proposition does not
assert that such coefficients exist for every attainable pair.

The connection with Lagrange multipliers explains why this form is
natural. If a minimizer takes values strictly between zero and one and
admits Lagrange multipliers for the balance and moment constraints, its
stationarity equation equates the derivative of the pointwise cost to
a linear combination of the constraint weights. The balance constraints
contribute a source-specific constant $\alpha_S$, while the two moment
constraints contribute $\beta X$ and $\gamma X^2$. Thus
\[
\log\frac{r_S(Z)}{1-r_S(Z)}=\alpha_S+\beta X+\gamma X^2.
\]
Solving this equation for $r_S(Z)$ gives the logistic--quadratic form.

Finite coefficients can fail to exist at the boundary of the attainable
moment set. For example, consider the largest attainable value of $m$.
By sourcewise balance, the term $aS$ in $X=aS+Z$ makes no contribution to
$m=2\Ezero[Xr_S(Z)]$. Thus maximizing $m$ amounts to maximizing
$\Ezero[Zr_S(Z)]$. The rule $r_s(z)=\mathbf 1_{\{z>0\}}$ is balanced and
attains this maximum: for $z>0$, the product $zr_s(z)$ is largest when
$r_s(z)=1$; for $z<0$, it is largest when $r_s(z)=0$. These choices are
forced almost everywhere at the maximum. A logistic rule with finite
coefficients always takes values strictly between zero and one, so it
cannot attain this boundary moment pair.

This limitation does not affect the main theorem: the bound $G\leq C$
was proved directly for every admissible rule, without assuming a
logistic representation.
\end{remark}

\section{Relation to a finite counting entropy}\label{sec:counting}

We now distinguish three objects: the number of assignments, its logarithm, and its logarithm divided by the total sample size $N$. The information cost $C$ corresponds to a deficit in the third object. Consequently its contribution at the scale of the full sample is $NC$, with coefficient one under the present normalization.
A motivation for this comparison comes from the partition weights in equation (78) of Bahraini and Sadeghi \cite{bahraini-sadeghi}, in the broader context of energy--entropy trade-offs in variational inference \cite{wainwright-jordan}. The counting argument below explains the appearance of an assignment-entropy term. It does not identify the complete finite-sample variational objective with $G-C$ or establish concentration of the normalized partition weights or convergence of maximizers.

\subsection{Exact counting for a fixed finite binning}
Fix a finite measurable partition $B_1,\ldots,B_L$ of the noise space, discarding bins of zero Gaussian probability. Define
\[
p_\ell=\int_{B_\ell}\phi(z)\,dz,
\qquad
r_{s\ell}=\frac{1}{p_\ell}\int_{B_\ell}r_s(z)\phi(z)\,dz.
\]
Thus $r_{s\ell}$ is the selection probability averaged under the original Gaussian noise law conditional on $Z\in B_\ell$, and $\sum_\ell p_\ell r_{s\ell}=1/2$.

Consider fixed data with $n_{s\ell}$ observations from source $s$ in bin $\ell$. Prescribe that exactly $k_{s\ell}$ of them receive output label $+1$. The number of assignments satisfying these cell counts is exactly
\[
\Omega_N(k)=\prod_{s=\pm1}\prod_{\ell=1}^L
\binom{n_{s\ell}}{k_{s\ell}}.
\]

The binomial coefficient counts which observations in one source-bin cell are assigned to group $+1$. Multiplying over cells counts all assignments with those prescribed cell totals. No probability distribution over assignments is needed for this exact combinatorial identity.
Using the binary entropy $H_b$ defined in \eqref{eq:binary-entropy}, for fixed $L$, elementary binomial bounds give, uniformly over all cell counts,
\[
\log\Omega_N(k)
=\sum_{s,\ell}n_{s\ell}H_b(k_{s\ell}/n_{s\ell})
+O(L\log(N+1)).
\]
Empty cells contribute zero. For any sequence of feasible integer cell counts satisfying
\[
\frac{n_{s\ell}}N\longrightarrow\frac12p_\ell,
\qquad
\frac{k_{s\ell}}{n_{s\ell}}\longrightarrow r_{s\ell},
\]
we therefore obtain
\[
\frac1N\log\Omega_N(k)\longrightarrow
h_L:=\frac12\sum_{s,\ell}p_\ell H_b(r_{s\ell}).
\]
At the representative rule $r_s=1/2$, the leading counting entropy is $\log2$. Thus the relative counting-entropy loss is
\[
C_L=\log2-h_L.
\]

The subscript $L$ indicates that we retain only the information in the chosen finite binning. The quantity $h_L$ is a logarithmic counting rate per observation; $C_L$ is its decrease from the fair-coin reference rate. Thus they are complementary quantities, not the same quantity.
Let $\Omega_N^{\mathrm{ref}}$ denote the number of assignments
that satisfy sourcewise balance, with no prescribed bin counts.
For even source counts $n_s$,
$\Omega_N^{\mathrm{ref}}=\prod_s\binom{n_s}{n_s/2}$;
its logarithm is $N\log2+O(\log(N+1))$. Odd source counts
require a rounding convention and do not change this leading rate.
Consequently, for fixed $L$ and along the feasible sequences above,
\begin{equation}\label{eq:counting-loss}
\frac1N
\log\frac{\Omega_N(k)}{\Omega_N^{\mathrm{ref}}}
\longrightarrow -C_L.
\end{equation}

\subsection{The population information cost as an entropy deficit}
Under the joint law \eqref{eq:selection-joint-law},
\[
H(Y\mid S,Z)
=\frac12\sum_{s=\pm1}\int_{\R}H_b(r_s(z))\phi(z)\,dz,
\qquad H(Y\mid S)=\log2.
\]
Hence the exact population identity is
\[
C=\log2-H(Y\mid S,Z).
\]

Here $H(Y\mid S,Z)$ is the residual uncertainty of the output choice after both source and noise are specified, averaged under the original law $P_0$. The equality is exact in the population model. By contrast, the formulas relating entropy to finite assignment counts have lower-order errors and require the limits described below.
For a nested sequence of finite partitions generating the Borel sigma-field modulo Gaussian-null sets, conditional-expectation convergence and boundedness of $H_b$ imply
\[
h_L\longrightarrow H(Y\mid S,Z),\qquad C_L\longrightarrow C.
\]
The order of statements matters: the finite-bin counting limit first takes $N\to\infty$ for a fixed partition; the population expression then follows by refinement. No uniform estimate for a number of bins growing with $N$ is asserted.

Thus $C$ is the per-observation loss of counting entropy relative to the representative balanced selection, not the counting entropy itself. Formally the two competing leading terms are a fit gain $NG$ and a relative log-multiplicity $-NC$. Turning this interpretation into a theorem for a partition sum requires control of fitting errors across each counted class, the actual coefficients in that sum, and the aggregation over classes. In particular, this argument does not justify replacing a class of partitions by a single representative likelihood.

\section{Consequences and scope}\label{sec:scope}
\begin{corollary}[Information penalties of strength at least one]
For every $T\geq1$ and every admissible selection,
\[
G-TC\leq0.
\]
Equality holds only for the representative rule \eqref{eq:representative}.
\end{corollary}
\begin{proof}
Write $G-TC=(G-C)-(T-1)C$ and apply Theorem~\ref{thm:main} and $C\geq0$.
\end{proof}

\begin{corollary}[Common odd centered rules]
Let $q:\R\to[-1/2,1/2]$ be measurable and odd, and take $r_s(z)=1/2+q(z)$ for both sources. Then the rule is admissible, $d=0$, and, with $m=2\EZ[Zq(Z)]$,
\[
G=\frac12\log\frac{v}{v-m^2}\leq C.
\]
Equality holds only when $q=0$ Gaussian-almost everywhere.
\end{corollary}
\begin{proof}
Oddness and symmetry of $Z$ imply $\EZ q(Z)=\EZ[Z^2q(Z)]=0$. Hence $b_+=b_-=m$ and $e_+=e_-=0$. Apply \eqref{eq:Gmom} and Theorem~\ref{thm:main}.
\end{proof}

\paragraph{Common non-unit source variance.}
The theorem also applies to $X=\mu+aS+\tau Z$ with $\mu\in\R$ and $\tau>0$: standardize by $(X-\mu)/\tau$ and replace $a$ by $a/\tau$. Both the fitting gain and information cost are invariant under this invertible affine change of observation coordinates.

\paragraph{What the result does not assert.}
The balance condition is imposed separately within each source. Removing that condition is a different problem. Apart from the elementary fixed-bin enumeration in Section~\ref{sec:counting}, the proof does not establish a finite-sample partition-sum formula, concentration of normalized partition weights, a uniform Laplace expansion, or a consequence for a larger variational objective with additional priors or constraints. Nor does the global value bound imply concavity or monotonicity along arbitrary feasible paths.

\paragraph{Reading the comparison at the sample scale.}
With total sample size $N$, the leading gain in the present population surrogate is $NG$, whereas the relative counting penalty is $NC$. Their difference is therefore $N(G-C)$. If another objective multiplies likelihoods or entropies by additional constants, those constants must be carried through explicitly; the theorem cannot remove or determine them.

\section{Conclusion}\label{sec:conclusion}
For balanced selections from two equal-variance Gaussian sources, the optimized Gaussian fitting gain is globally bounded by the information cost of the selection. A two-dimensional covariance argument proves the result for arbitrary measurable selection rules and yields a unique global optimizer. The argument avoids parametric restrictions, local expansions, and pathwise monotonicity assumptions.
\section*{Acknowledgements}
During manuscript preparation, I used GapGPT (OpenAI GPT-6 via API) to
revise the abstract, help draft explanations of selected steps in the
proofs, and discuss the presentation of the mathematical arguments. I
directed and reviewed the revisions, verified the mathematical statements
and arguments in the final manuscript, and take full responsibility for its
content.


\begin{thebibliography}{9}
 
 \bibitem{dempster-laird-rubin}
 A. P. Dempster, N. M. Laird, and D. B. Rubin.
 \newblock Maximum Likelihood from Incomplete Data via the EM Algorithm.
 \newblock \emph{Journal of the Royal Statistical Society: Series B}, 39(1):1--38, 1977.
 
 \bibitem{celeux-govaert}
 G. Celeux and G. Govaert.
 \newblock A Classification EM Algorithm for Clustering and Two Stochastic Versions.
 \newblock \emph{Computational Statistics \& Data Analysis}, 14(3):315--332, 1992.
 
 \bibitem{neal-hinton}
 R. M. Neal and G. E. Hinton.
 \newblock A View of the EM Algorithm that Justifies Incremental, Sparse, and Other Variants.
 \newblock In M. I. Jordan, ed., \emph{Learning in Graphical Models}, pp. 355--368. Kluwer Academic Publishers, 1998.

\bibitem{bahraini-sadeghi}
A. Bahraini and S. Sadeghi.
\newblock Mean Field Variational Bayesian Inference and Statistical Mechanics of Gaussian Mixture Model.
\newblock \href{https://arxiv.org/abs/2601.02418v2}{arXiv:2601.02418v2}, 2026.

\bibitem{cover-thomas}
T. M. Cover and J. A. Thomas.
\newblock \emph{Elements of Information Theory}.
\newblock 2nd ed., Wiley-Interscience, 2006.

\bibitem{melbourne-et-al}
J. Melbourne, S. Talukdar, S. Bhaban, M. Madiman, and M. V. Salapaka.
\newblock The Differential Entropy of Mixtures: New Bounds and Applications.
\newblock \emph{IEEE Transactions on Information Theory}, 68(4):2123--2146, 2022.

\bibitem{wainwright-jordan}
M. J. Wainwright and M. I. Jordan.
\newblock Graphical Models, Exponential Families, and Variational Inference.
\newblock \emph{Foundations and Trends in Machine Learning}, 1(1--2):1--305, 2008.

\bibitem{banerjee-et-al}
A. Banerjee, S. Merugu, I. S. Dhillon, and J. Ghosh.
\newblock Clustering with Bregman Divergences.
\newblock \emph{Journal of Machine Learning Research}, 6:1705--1749, 2005.

\bibitem{csiszar}
I. Csisz\'ar.
\newblock $I$-Divergence Geometry of Probability Distributions and Minimization Problems.
\newblock \emph{The Annals of Probability}, 3(1):146--158, 1975.

\end{thebibliography}
\end{document}